\documentclass[conference]{IEEEtran}
\usepackage[T1]{fontenc}
\usepackage{amsmath,amssymb}
\usepackage{booktabs}
\usepackage{tabularx}
\usepackage{xcolor}
\usepackage{tikz}
\usetikzlibrary{arrows.meta,positioning,shapes.geometric,calc,fit}
\usepackage{pgfplots}
\pgfplotsset{compat=1.17}
\usepackage{listings}
\usepackage[hidelinks]{hyperref}
\newcommand{\Approve}{\mathsf{Approve}}
\newcommand{\Token}{\mathsf{Token}}
\hypersetup{pdftitle={Hardening Single Sign-On for a Multi-Tenant, Multi-Product Financial Platform},pdfauthor={Tomisin Fagbola and Olaoluwa Akerele}}

\begin{document}

\title{Hardening Single Sign-On for a Multi-Tenant,\\Multi-Product Financial Platform:\\
Proof-Bound Grants, Tenant-Scoped Handoff,\\and Step-Up Access for AI Agents}

\author{\IEEEauthorblockN{Tomisin Fagbola}
\IEEEauthorblockA{SuperSolutions Technology Limited\\
tomisinfagbola@gmail.com}
\and
\IEEEauthorblockN{Olaoluwa Akerele}
\IEEEauthorblockA{SuperSolutions Technology Limited\\
akereleolaoluwa04@gmail.com}}

\maketitle

\begin{abstract}
Business-to-business financial platforms often place many products behind one single sign-on (SSO) service, where a
user can belong to several customer organizations with different roles. AI agents that call these products through
the Model Context Protocol (MCP) raise the stakes: an agent should act only on access that a person has just approved,
for one organization. We present a hardening design for such an SSO, built entirely from standard OpenID Connect
extension points: a single-use proof grant that replaces the password grant, tenant-scoped product handoff, permission
narrowing with online re-checks, and a step-up flow that ties each agent connection to one approved request, one
browser, one organization and one unused one-time code. A Tamarin model proves the central approval properties and
finds the one attack the design cannot stop: a live-relayed phishing code. All nine findings of an independent
penetration test are reproduced as attacks and blocked in the system's 801-case regression suite, and component-level
measurements show sub-millisecond overhead and revocation within a one-minute bound.
\end{abstract}


\section{Introduction}

Single sign-on (SSO) is the front door of a modern financial platform. One identity service authenticates every person
and machine, decides which products they may use, and issues the tokens that product APIs trust. When the platform
serves many customer organizations (\emph{tenants}) and many products, the SSO is where tenant isolation is either
enforced or lost.

OAuth 2.0~\cite{rfc6749}, OpenID Connect (OIDC)~\cite{oidc} and the OAuth Security Best Current
Practice~\cite{rfc9700} define how tokens are requested and protected. They deliberately leave several policy decisions
to each deployment: which tenant a token acts for when a user belongs to several, how fresh a second factor must be,
and how quickly a removed membership must stop working. Deployments fill these gaps with custom code, and empirical
studies show this is where SSO systems usually fail~\cite{wang2012,sun2012}.

AI agents widen the gap. Through MCP~\cite{mcp}, an AI client calls a platform's APIs via an MCP server (here called the
\emph{broker}) that holds an OAuth grant. A person notices a dashboard showing the wrong organization; an agent does not.
A grant silently bound to the wrong tenant, or approved with a replayed one-time code, is therefore more dangerous in an
agent's hands.

\textbf{A running example.} A finance manager belongs to two merchant organizations, A and B, on the same platform. She
connects an AI assistant to the platform so that it can read card transactions for organization~A. Three things must
hold. The assistant must receive access to A only, never to B. It must receive it only because \emph{she} approved
\emph{this} connection, from \emph{her} browser, with a fresh code. And if she is later removed from A, the
assistant's access must stop within a known time. This paper shows how to guarantee these properties in a production
SSO, and states precisely where the guarantees end.

\textbf{The system.} We report on the SSO of a production B2B financial platform that serves internal operators and
merchant organizations across several product lines. Over roughly a year of development, an independent vulnerability
assessment and penetration test (VAPT) reshaped its authentication core, and a login path for an MCP broker was added.

\textbf{Contributions.}
\begin{enumerate}
\item A reusable hardening design for multi-tenant financial SSO with AI-agent access, positioned against the closest
standards by what each provides, what it leaves to deployments and what the design adds (Sections~\ref{sec:background}
and~\ref{sec:design}, Table~\ref{tab:positioning}).
\item Precise definitions of the guarantees, including a bounded revocation delay and a distinction between reusing a
code and replaying a transaction (Section~\ref{sec:threat}).
\item A formal model of the agent-approval flow in the Tamarin prover, with machine-checked proofs and one machine-found
attack that separates relaying a second factor from transferring an approval (Section~\ref{sec:formal}).
\item An evaluation that keeps its kinds of evidence apart (formal proof, tests and measurements) and reports, for each
of nine real penetration-test findings, the attack, the expected and the observed outcome (Section~\ref{sec:eval}).
\end{enumerate}

\section{Background, Related Work and Positioning}\label{sec:background}

\textbf{Terms.} An \emph{access token} is a signed statement (a JWT) that an API accepts as proof of who the caller is
and what it may do. A \emph{grant} is a way of obtaining tokens, for example by exchanging a one-time authorization
code. A \emph{TOTP code} is the six-digit time-based code from an authenticator app. \emph{Step-up} means asking for
a fresh second factor before a sensitive action.

\textbf{Standards.} The authorization-code grant with PKCE~\cite{rfc7636} is the recommended interactive flow, and
RFC~9700 states that the resource-owner password grant must not be used~\cite{rfc9700}. Token
Exchange~\cite{rfc8693} defines how one token is traded for another. Step-up authentication~\cite{rfc9470} lets an API
demand a stronger or more recent authentication. Rich Authorization Requests~\cite{rfc9396} carry transaction details
in a grant, and the PSD2 technical standards~\cite{psd2} require \emph{dynamic linking} of strong authentication to a
payment's amount and payee. Resource indicators~\cite{rfc8707} and the JWT access-token profile~\cite{rfc9068}
restrict audiences; DPoP~\cite{rfc9449} and mutual TLS~\cite{rfc8705} bind tokens to their sender. The MCP
authorization specification~\cite{mcp} profiles OAuth~2.1 and protected-resource metadata~\cite{rfc9728} for MCP
clients and servers.

\textbf{Analyses.} Fett et al.\ formally analysed OAuth~2.0~\cite{fett2016} and OIDC~\cite{fett2017} and found
protocol-level attacks. Empirical studies of deployed SSO~\cite{wang2012,sun2012} found most failures in
implementation and integration logic. Our penetration-test findings fit the second pattern: all lay in custom code
around a correct protocol engine.

\textbf{Positioning.} None of these standards is deficient; each deliberately leaves policy to the deployment.
Table~\ref{tab:positioning} states, for each, what it provides, what it does not prescribe, and what our design adds.
Our claim is therefore narrow: we contribute a concrete, analysed and measured \emph{composition policy} for
multi-tenant financial SSO with agent access, not new cryptographic or protocol mechanisms. The closest prior concept is
dynamic linking, which binds authentication to payment details; we bind it instead to an OAuth transaction, a browser
and a tenant, because an agent connection authorizes a class of future calls rather than one payment.

\textbf{What generalizes.} Four practices from this paper can be applied to other deployments:
\begin{itemize}
\item \emph{Bind approval to the exact request.} Hash the agent's complete authorization request, store the hash with a
browser secret in a single-use record, and consume that record atomically before issuing a code
(Sections~\ref{sec:broker} and~\ref{sec:formal}).
\item \emph{Have one source of tenant truth.} Take the tenant only from an authenticated session, sign it into every
token, and re-check it at every point of use (Fig.~\ref{fig:tenant}).
\item \emph{Put single-use checks in a shared store,} and state revocation as an explicit time bound rather than as
``immediate'' (Sections~\ref{sec:impl} and~\ref{sec:eval}).
\item \emph{Model the second factor, not only the protocol.} A model in which the adversary can relay the second factor
separates what the design guarantees from what the factor cannot (Section~\ref{sec:formal}).
\end{itemize}

\begin{table*}[t]
\centering
\caption{Positioning against the closest standards and approaches}\label{tab:positioning}
\footnotesize
\begin{tabularx}{\textwidth}{@{}p{2.6cm}XXX@{}}
\toprule
Standard / approach & What it provides & What it does not prescribe & What this design adds\\
\midrule
PKCE~\cite{rfc7636}, OIDC state/nonce~\cite{oidc} & Binds the authorization code to the client instance; protects the
client against CSRF and ID-token replay & Server-side binding of the \emph{human approval} to one request, one browser
and one tenant & A binding over the full request, consumed once with a browser secret and a tenant (\S\ref{sec:broker})\\
Token Exchange~\cite{rfc8693} & A request format for trading one token for another & How the new token's
entitlements are derived; replay limits on the input & Handoff entitlements recomputed from the database per tenant;
short-lived single-use proof (\S\ref{sec:handoff})\\
Step-up authentication~\cite{rfc9470} & An API challenge for a stronger or more recent authentication & How
freshness is enforced; whether a factor may be reused & A fresh TOTP per agent connection, each code accepted once per
user across replicas (\S\ref{sec:broker})\\
Rich Authorization Requests~\cite{rfc9396}; PSD2 dynamic linking~\cite{psd2} & Binds authorization or authentication
to transaction details (e.g., amount, payee) & Binding to a tenant; agent connections that cover many later calls &
Binding to tenant and OAuth transaction; typed tokens for agent connections\\
Resource indicators~\cite{rfc8707}, JWT profile~\cite{rfc9068} & Audience restriction of tokens & Tenant restriction;
revocation before expiry & Product access needs scope \emph{and} audience; online permission checks with bounded
delay (\S\ref{sec:narrow})\\
DPoP~\cite{rfc9449}, mTLS~\cite{rfc8705} & Sender-constrained tokens & --- & Not adopted; a stated residual risk
(\S\ref{sec:residual})\\
MCP authorization~\cite{mcp} & OAuth~2.1 profile for MCP clients and servers & Tenant binding; human step-up before an
agent connection exists & The broker flow of \S\ref{sec:broker}, verified in \S\ref{sec:formal}\\
\bottomrule
\end{tabularx}
\end{table*}

\section{System Overview}\label{sec:system}

\begin{figure}[t]
\centering
\begin{tikzpicture}[font=\scriptsize, box/.style={draw,rounded corners=2pt,align=center,minimum height=7mm,inner sep=2pt}]
\node[box,minimum width=17mm] (spa) {Portal SPA\\(browser)};
\node[box,minimum width=17mm,below=4mm of spa] (mcp) {MCP broker\\(+ AI clients)};
\node[box,minimum width=17mm,below=4mm of mcp] (m2m) {Merchant\\machine clients};
\node[box,thick,minimum width=22mm,minimum height=27mm,right=9mm of mcp] (sso) {\textbf{SSO service}\\OIDC engine\\proof grant\\handoff\\broker policy\\permission API};
\node[box,minimum width=15mm,right=8mm of sso.north east,anchor=north west] (pg) {PostgreSQL};
\node[box,minimum width=15mm,below=2mm of pg] (rd) {Redis};
\node[box,minimum width=15mm,below=3mm of rd] (api) {Product\\APIs};
\draw[-{Latex}] (spa) -- node[above,sloped]{\tiny login, MFA} (sso.west|-spa);
\draw[-{Latex}] (mcp) -- node[above]{\tiny code+PKCE} (sso.west|-mcp);
\draw[-{Latex}] (m2m) -- node[above,sloped]{\tiny client creds} (sso.west|-m2m);
\draw[{Latex}-{Latex}] (sso.east|-pg) -- (pg);
\draw[{Latex}-{Latex}] (sso.east|-rd) -- (rd);
\draw[{Latex}-{Latex}] (sso.east|-api) -- node[above]{\tiny perms?} (api);
\end{tikzpicture}
\caption{System overview. People, AI agents (through the broker) and machines obtain tokens from the SSO. Product APIs
validate the JWT locally and ask the SSO for the caller's permissions.}\label{fig:system}
\end{figure}
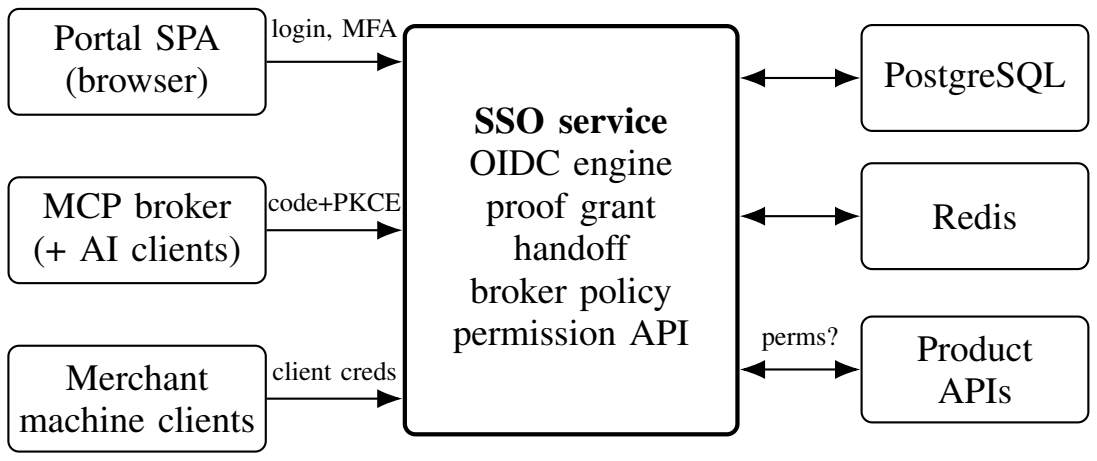

Fig.~\ref{fig:system} shows the system. The SSO is a .NET service built on a community-maintained fork of
IdentityServer4 (Section~\ref{sec:maint}) and ASP.NET Core Identity, running as several stateless replicas. PostgreSQL
stores users, organizations, roles, products and OIDC configuration; Redis stores short-lived security state and a
permission cache.

An organization is either internal (operated by the platform) or a merchant. A user can belong to several
organizations and holds roles per organization; each role belongs to one product, and each organization is approved
for a subset of products. The system defines several hundred named permissions. Three kinds of clients obtain tokens:
the portal single-page application, the MCP broker acting for AI clients, and merchant machine clients using client
credentials. Product APIs validate the JWT locally and then ask the SSO for the caller's permissions through a client
library that caches the answer for at most one minute and never beyond the token's expiry.

\section{Threat Model and Guarantees}\label{sec:threat}

\textbf{Adversary.} A web attacker who can (a) send arbitrary requests to every public SSO endpoint at high rate from
many addresses; (b) host pages and lure a logged-in user into starting an OAuth flow, including in a second tab; (c)
hold valid credentials for \emph{some} tenant and try to cross into another; (d) learn TOTP codes the user has already
used, a user's password, or an authorization code in transit; and (e) tamper with every client-supplied parameter.
\textbf{Out of scope:} a compromised SSO host or signing key, malware on the user's device, and a malicious broker
operator.

\textbf{Definition 1 (Transaction binding).} For an authorization request with client $c$, redirect URI $r$, scope set
$S$, state $\sigma$, nonce $\nu$, PKCE challenge $\chi$ and method $m$, the binding is
$B = H(c, r, S, \sigma, \nu, \chi, m)$ with $H$ = SHA-256.

\textbf{Definition 2 (Approval and token events).} $\Approve(u,t,B)$ occurs when user $u$, in a portal session for
tenant $t$, submits a TOTP code on the confirmation page of the request bound to $B$. $\Token(u,t,B)$ occurs when the SSO
issues a broker access token for user $u$ and tenant $t$ from a code issued for $B$.

\textbf{Guarantees.} G2--G4 are stated over these events and checked formally in Section~\ref{sec:formal}.
\begin{itemize}
\item \textbf{G1 Authentication integrity.} No interactive token is issued without a server-side check of password
\emph{and} second factor, or an authenticated server-side handoff. No request field can assert either.
\item \textbf{G2 Approval agreement and injectivity.} Every $\Token(u,t,B)$ is preceded by $\Approve(u,t,B)$ by $u$
itself, and at most one token is issued per $B$, unless $u$'s TOTP key is compromised, or $u$'s password is stolen
\emph{and} a code is relayed live (Section~\ref{sec:formal}).
\item \textbf{G3 Tenant binding.} The tenant in every token is the tenant the user selected in an authenticated session;
no client-supplied value can change it.
\item \textbf{G4 Code single use.} A TOTP code is accepted at most once per user within its validity window, as NIST
SP~800-63B requires of one-time-password verifiers~\cite{nist80063b}. G4 is not a transaction-replay guarantee: replay
of a transaction is prevented by G2, while G4 stops one code from authorizing two different transactions.
\item \textbf{G5 Least privilege.} A token reaches only products named in both its scope and its audience; broker tokens
cannot reach SSO management APIs.
\item \textbf{G6 Bounded revocation delay.} After a membership is removed, a user disabled, an organization suspended or
a role deactivated, product APIs that use the permission library stop granting the affected permissions within
$\Delta \le \min(c, \text{remaining token lifetime})$, where $c$ is the permission-cache lifetime (one minute in this
deployment), and at the next request for machine tokens. G6 does not shorten a JWT's validity at an API that never
consults the SSO.
\item \textbf{G7 Non-enumeration.} Unauthenticated callers cannot learn which accounts, organizations or clients exist.
\end{itemize}

\section{Design}\label{sec:design}

Every mechanism uses an extension point the OIDC engine already provides; the protocol engine itself is unmodified. The
custom security logic is about 1,600 lines.

\subsection{Verified-Authentication Proof Grant}\label{sec:proof}

The portal originally used the password grant, and to support MFA and product handoff its validator accepted
client-supplied markers meaning ``TOTP already verified'' or ``skip password check''. The penetration test showed that a
client could simply send them (V1). Now the portal never sends a password to the token endpoint. The SSO's login API
checks password, lockout and TOTP, then creates a \emph{proof}: a 256-bit random handle stored in Redis for a few seconds
and removed atomically on first use. The proof records the user, their security stamp, the client, the exact requested
scope set, the selected organization and, for handoffs, the target product. A custom extension grant redeems it; the
validator requires client and scope set to match, then re-checks that the user is enabled, not deleted, not locked out,
has the same security stamp and is still a member of an active organization. A database migration rewrote every
client's password grant to the new type, and its rollback refuses to restore the old grant.

\subsection{MFA Enrollment and Recovery}\label{sec:recovery}

Second-factor management is part of the authentication core and must fail safely. First-time enrollment consumes its
setup challenge once, then commits recovery codes, the MFA flag and a new security stamp in \emph{one} database
transaction before any proof is created; a failure rolls everything back and issues no tokens. If enrollment commits but
the automatic login that follows fails, the user still receives the saved recovery codes and is asked to sign in
again; MFA is never undone after an ambiguous token-endpoint timeout, because tokens may already exist for the committed
enrollment.

Resetting an authenticator with a recovery code follows the same rules. The reset first claims the same single-use
login challenge as a TOTP verification, so of two competing requests only one proceeds and the loser leaves the recovery
codes untouched. Redeeming the recovery code, rotating the authenticator key, disabling MFA and updating the security
stamp then happen in one database transaction, and the new setup challenge is prepared before the commit. A failure at
any stage rolls the account back to its original authenticator and recovery codes. A setup challenge written to the
cache before a failed commit is useless, because it is bound to the security stamp that was never committed. Recovery
attempts are limited per user across challenges.

\subsection{Tenant-Scoped Product Handoff}\label{sec:handoff}

A user moves from the portal to a product through a short-lived, single-use code. Its scopes are computed from the
database, not from the caller or the client's configured grants: a product is included only if it is active, the user
holds an active role for it \emph{in the current organization}, and (for merchants) the organization's approval for it
is in force. The user also needs a product-switch permission. Two products with stricter isolation are never combined
with others. Redemption goes through the proof grant, so every handoff token inherits its re-checks.

\subsection{Permission Narrowing and Bounded Revocation}\label{sec:narrow}

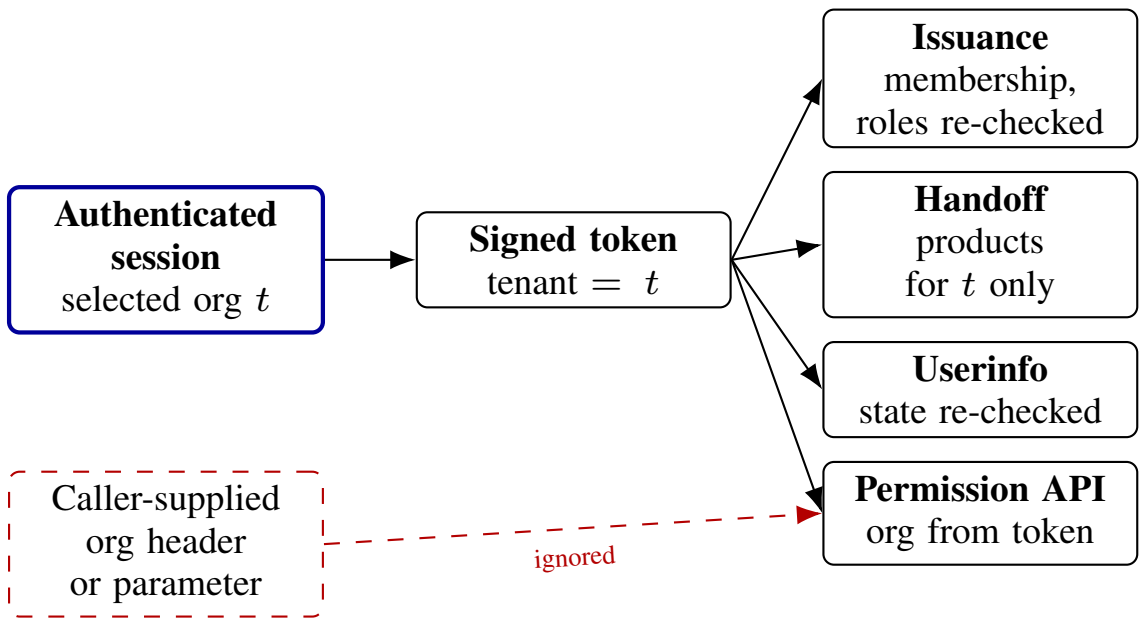
\begin{figure}[t]
\centering
\begin{tikzpicture}[font=\scriptsize, box/.style={draw,rounded corners=2pt,align=center,inner sep=2.5pt,text width=19mm}]
\node[box,draw=blue!60!black,thick] (sess) {\textbf{Authenticated session}\\selected org $t$};
\node[box,right=6mm of sess] (tok) {\textbf{Signed token}\\tenant $= t$};
\node[box,right=6mm of tok,yshift=12mm] (iss) {\textbf{Issuance}\\membership, roles re-checked};
\node[box,below=1.5mm of iss] (ho) {\textbf{Handoff}\\products for $t$ only};
\node[box,below=1.5mm of ho] (ui) {\textbf{Userinfo}\\state re-checked};
\node[box,below=1.5mm of ui] (perm) {\textbf{Permission API}\\org from token};
\node[box,draw=red!70!black,dashed,below=9mm of sess] (hdr) {Caller-supplied org header or parameter};
\draw[-{Latex}] (sess) -- (tok);
\foreach \n in {iss,ho,ui,perm} \draw[-{Latex}] (tok.east) -- (\n.west);
\draw[-{Latex},red!70!black,dashed] (hdr.east) -- node[below,sloped]{\tiny ignored} (perm.west);
\end{tikzpicture}
\caption{One source of tenant truth. The tenant comes only from the authenticated session, is signed into the token,
and is re-checked at every point of use; caller-supplied organization values never select it.}\label{fig:tenant}
\end{figure}

Fig.~\ref{fig:tenant} summarizes where the tenant is enforced. A product API grants access only if its product appears
in \emph{both} the token's scope and its audience; shared scopes never authorize another product. The SSO resolves
permissions against the organization in the \emph{signed} token, ignores caller-supplied organization headers, and
re-checks organization, membership, active roles, active products and approvals on every uncached query. A version
field makes a mixed deployment fail closed. Machine clients are introspected on every request, and their tokens are
short-lived. For interactive refresh, a session idle beyond a configured window must step up with TOTP; handoff tokens
are exempt only through a signed exemption claim.

\subsection{Step-Up Access for MCP Brokers}\label{sec:broker}

\begin{figure}[t]
\centering
\begin{tikzpicture}[font=\scriptsize,>=Latex]
\foreach \x/\n in {0/Broker,1.9/Browser\,/\,user,3.8/SSO,5.5/Redis}{
  \node[draw,rounded corners=2pt,inner sep=2pt] at (\x,0) {\n};
  \draw[gray] (\x,-0.25) -- (\x,-6.0);}
\node[anchor=east] at (-0.35,-0.65) {\tiny 1 bind};
\draw[->] (0,-0.55) -- node[above,fill=white,inner sep=1pt]{\tiny authorize + PKCE} (3.8,-0.55);
\draw[->] (3.8,-0.85) -- node[above,fill=white,inner sep=1pt]{\tiny set-if-new attempt} (5.5,-0.85);
\node[anchor=east] at (-0.35,-1.55) {\tiny 2 tenant};
\draw[<->] (1.9,-1.5) -- node[above,fill=white,inner sep=1pt]{\tiny login, MFA, org} (3.8,-1.5);
\node[anchor=east] at (-0.35,-2.4) {\tiny 3 step up};
\draw[->,thick,blue!60!black] (1.9,-2.3) -- node[above,fill=white,inner sep=1pt]{\tiny fresh TOTP} (3.8,-2.3);
\draw[->] (3.8,-2.6) -- node[above,fill=white,inner sep=1pt]{\tiny limit; record code} (5.5,-2.6);
\node[anchor=east] at (-0.35,-3.35) {\tiny 4 consume};
\draw[->] (3.8,-3.25) -- node[above,fill=white,inner sep=1pt]{\tiny compare-and-delete} (5.5,-3.25);
\draw[->] (3.8,-3.6) -- node[above,fill=white,inner sep=1pt]{\tiny one-time code} (1.9,-3.6);
\draw[->] (1.9,-3.9) -- node[above,fill=white,inner sep=1pt]{\tiny redirect} (0,-3.9);
\node[anchor=east] at (-0.35,-4.65) {\tiny 5 exchange};
\draw[->] (0,-4.55) -- node[above,fill=white,inner sep=1pt]{\tiny code + secret + verifier} (3.8,-4.55);
\draw[->] (3.8,-4.95) -- node[above,fill=white,inner sep=1pt]{\tiny typed JWT} (0,-4.95);
\draw[->] (0,-5.55) -- node[above,fill=white,inner sep=1pt]{\tiny userinfo (re-check)} (3.8,-5.55);
\end{tikzpicture}
\caption{MCP broker authorization. Only step 3 needs the person; every other step re-binds the same transaction
binding $B$ and tenant.}\label{fig:broker}
\end{figure}
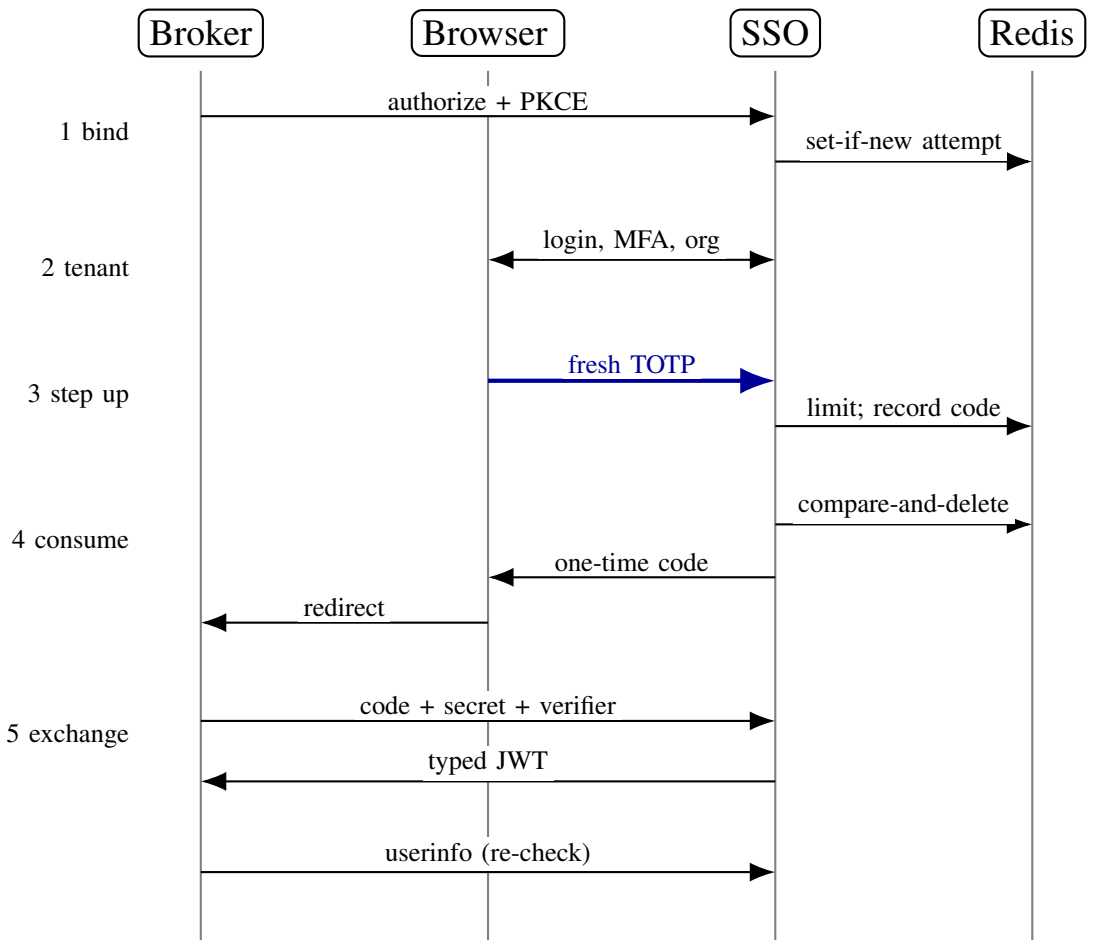

The broker is a confidential client restricted to the authorization-code grant with PKCE (S256), JWT access tokens, no
refresh tokens, no browser cross-origin access and a fixed list of redirect URIs. The SSO checks this full
configuration on every request, so a configuration change disables the flow rather than widening it. Each
authorization request must carry exactly one value of every protocol parameter; request objects,
\texttt{prompt=consent} and non-query response modes are rejected; and the scope set must contain \texttt{openid}, have
no duplicates and use only registered scopes. Fig.~\ref{fig:broker} shows the flow; in the running example, steps 2
and~3 are where the finance manager picks organization~A and types her code.
\begin{enumerate}
\item \textbf{Bind.} The SSO computes $B$ and stores an \emph{attempt} $\langle \mathit{returnUrl}, H(s), B\rangle$
under a fresh 256-bit handle for a few minutes, only if the handle is new. The browser secret $s$ goes into an
HttpOnly, Secure, host-only cookie.
\item \textbf{Tenant.} The user signs in to the portal as usual and selects one organization. Switching organization
ends the portal session; the attempt survives.
\item \textbf{Step up.} The confirmation page shows the account, the organization and the broker host. The SSO accepts a
TOTP code only if $s$ matches, the portal session belongs to that organization's client, the user is an active member,
and the organization has the product approved with an active product role. A small per-user attempt budget applies
across replicas, and every accepted code is recorded for longer than its acceptance window so it cannot be used again.
\item \textbf{Consume.} A compare-and-delete script removes the attempt only if it is unchanged. The SSO issues a
short-lived authentication cookie bound to $B$ and the tenant, and resumes authorization.
\item \textbf{Exchange.} The broker redeems the one-time code with its secret and PKCE verifier.
\end{enumerate}

\textbf{Isolation from other clients.} Enabling the broker leaves the login page and cookie used by every other OIDC
client unchanged. A per-client interaction handler reads the broker's dedicated cookie only for a validated broker
request, and only if the cookie's binding equals $B$ exactly. An ordinary SSO session therefore can never stand in for
the broker confirmation, the broker cookie is never read for another client, and a broker code is never tied to an
unrelated interactive session. Standard silent-login (\texttt{prompt=none}) errors are preserved.

Broker tokens carry a tenant claim, a signed organization claim, a fingerprint of the security stamp and a token-type
claim that SSO management APIs reject. A product's audience is added only if its scope was requested. Membership,
account state, security stamp and product roles are re-checked at issuance and at every userinfo call.

\section{Implementation}\label{sec:impl}

Table~\ref{tab:ext} lists where each mechanism attaches to the OIDC engine. Because the SSO runs as several replicas,
every single-use check is atomic in Redis rather than in process memory, using three primitives:

\noindent\begin{minipage}{\columnwidth}
\begin{lstlisting}
-- create-once (attempts, proofs, used TOTP codes)
SET key value EX ttl NX
-- consume-if-unchanged (attempt handles)
if redis.call('GET',KEYS[1])==ARGV[1]
then return redis.call('DEL',KEYS[1]) else return 0 end
-- bounded counter (per-user and per-identifier limits)
local n=redis.call('INCR',KEYS[1])
if n==1 then redis.call('EXPIRE',KEYS[1],ARGV[1]) end
return n
\end{lstlisting}
\end{minipage}

\noindent
A middleware also limits the request rate per client IP across the login, TOTP, enrollment, password-reset and
discovery endpoints. Non-production environments can relax TOTP checks for testing; production deployments always
enforce them, and tests assert this.

\begin{table}[t]
\centering
\caption{Mechanisms and the OIDC extension points they use}\label{tab:ext}
\footnotesize
\begin{tabular}{@{}ll@{}}
\toprule
Mechanism & Extension point\\
\midrule
Proof grant (\S\ref{sec:proof}) & Extension-grant validator\\
Handoff (\S\ref{sec:handoff}) & Application command + proof grant\\
Tenant-aware claims & Profile service (issuance, userinfo)\\
Idle step-up, IP allowlists & Composed token-request validators\\
Broker policy (\S\ref{sec:broker}) & Authorize-request validator;\\
 & per-client interaction-response generator\\
Typed tokens & API-side token validator\\
\bottomrule
\end{tabular}
\end{table}

\section{Formal Analysis of the Broker Flow}\label{sec:formal}

\textbf{Model.} Tamarin~\cite{tamarin} is a tool that explores every possible behaviour of an attacker against a
protocol model and either proves a stated property or produces a concrete attack. We modelled the flow of
Fig.~\ref{fig:broker} in Tamarin (version 1.10.0, Maude 3.4). Browser--SSO and broker--SSO TLS channels are secure. The
Redis primitives are modelled as facts that can be consumed only once: an attempt per handle, a code per user and time
window, and an authorization code. A TOTP code is $\mathit{totp}(k, w)$ for the user's key $k$ and a public time window
$w$; the acceptance tolerance across adjacent windows is not modelled. The adversary controls the network, may start
authorization requests in its own browser or lure an honest browser into any request, learns every code after it has
been used, and may reveal a user's password, reveal a TOTP key, or phish a user so that a code is relayed live. The
model has 17 rules and accompanies the paper.

\textbf{Results.} Table~\ref{tab:lemmas} lists the lemmas. Tamarin proved approval agreement (G2, G3), one token per
transaction (G2), single use of each code (G4), secrecy of the browser secret, binding of each attempt to its browser,
and that the broker accepts only tokens for transactions it started, automatically and in under 2\,s in total. As
intended, it \emph{falsified} approval agreement once the live-relay exclusion is removed, and returned this attack:
\begin{enumerate}
\item The broker starts transaction $B$, for example because the attacker connected its own AI client, so every input of
$B$ is visible to the attacker.
\item The attacker, holding $u$'s stolen password, opens the same request in its \emph{own} browser and obtains its own
attempt and browser secret for the same $B$.
\item $u$ approves a broker transaction through a phishing proxy that relays the TOTP code live.
\item The attacker submits the relayed code first, in its own session for $B$, selecting any tenant $t'$ of $u$; the SSO
consumes the attacker's attempt and the code.
\item The attacker injects the resulting authorization code into the broker's callback; the broker receives a token for
$(u, t', B)$, a pairing $u$ never approved.
\end{enumerate}

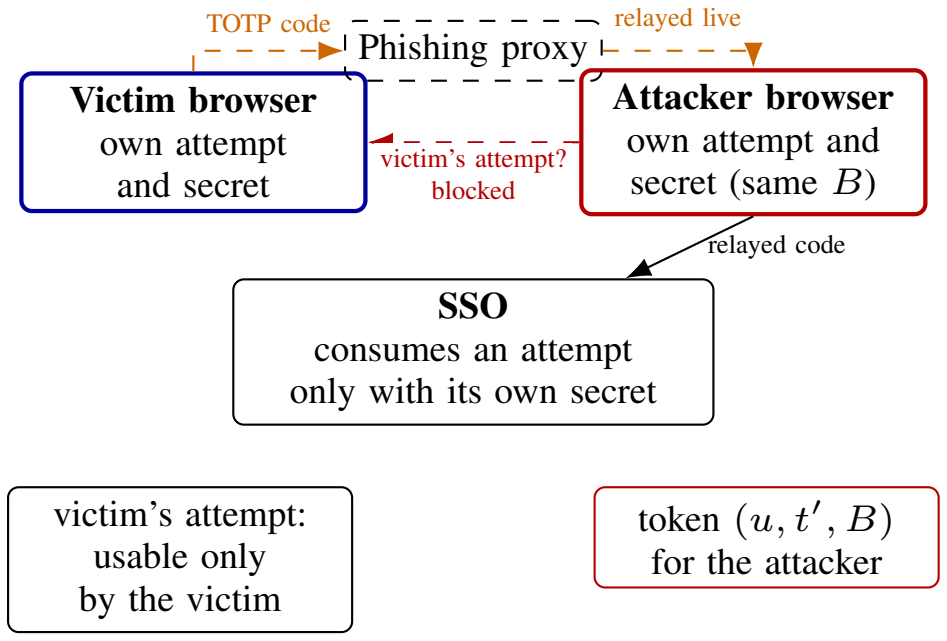
\begin{figure}[t]
\centering
\begin{tikzpicture}[font=\scriptsize, box/.style={draw,rounded corners=2pt,align=center,inner sep=2.5pt}]
\node[box,draw=blue!60!black,thick,text width=21mm] (v) {\textbf{Victim browser}\\own attempt and secret};
\node[box,draw=red!70!black,thick,text width=21mm,right=14mm of v] (a) {\textbf{Attacker browser}\\own attempt and secret (same $B$)};
\node[box,dashed,above=4mm of $(v)!0.5!(a)$] (p) {Phishing proxy};
\node[box,text width=30mm,below=9mm of $(v)!0.5!(a)$] (s) {\textbf{SSO}\\consumes an attempt only with its own secret};
\draw[-{Latex},dashed,orange!80!black] (v.north) |- node[above,pos=0.75]{\tiny TOTP code} (p.west);
\draw[-{Latex},dashed,orange!80!black] (p.east) -| node[above,pos=0.25]{\tiny relayed live} (a.north);
\draw[-{Latex}] (a.south) -- node[right]{\tiny relayed code} (s);
\draw[-{Latex},red!70!black,dashed] (a.west) -- node[below,font=\tiny,align=center,fill=white,inner sep=1pt]{victim's attempt?\\blocked} (v.east);
\node[box,below left=4mm and -8mm of s,text width=21mm] {victim's attempt: usable only by the victim};
\node[box,draw=red!70!black,below right=4mm and -8mm of s,text width=21mm] {token $(u,t',B)$ for the attacker};
\end{tikzpicture}
\caption{The live-relay attack versus browser binding. The relay moves the \emph{factor}, not the \emph{approval}: the
victim's attempt cannot be consumed without the victim's browser secret.}\label{fig:relay}
\end{figure}

This marks the limit of TOTP-based step-up, not a flaw in the binding: any second factor that is not tied to the
website's origin can be relayed. Note what the attacker does \emph{not} do: it never uses the victim's attempt, browser
secret or approval (Fig.~\ref{fig:relay}). It completes a different attempt, in its own browser, by authenticating as
the victim with the stolen password and the relayed code. An origin-bound factor such as WebAuthn would prevent the
relay in step~3; we list it as future work.

\textbf{What is proved and what is tested.} Proved in the model: the eight lemmas of Table~\ref{tab:lemmas}. Two of
them hold \emph{without any compromise exclusion}, even with a stolen password, a revealed TOTP key and a phished user:
the secret of an attempt created in an honest browser is never known to the adversary, and such an attempt can be
consumed only by that browser's own approval. Established by tests only: that the C\# code computes $B$ over exactly
these fields, compares the browser secret, consumes attempts atomically, sets the cookie attributes, enforces the
client and request policy, and isolates the broker from other clients.

\begin{table}[t]
\centering
\caption{Tamarin lemmas for the broker flow}\label{tab:lemmas}
\footnotesize
\begin{tabular}{@{}lll@{}}
\toprule
Lemma (goal) & Result & Steps\\
\midrule
Executable (sanity) & verified & 8\\
Approval agreement (G2, G3) & verified & 10\\
\quad without live-relay exclusion & \textbf{falsified} (trace) & 11\\
One token per transaction (G2) & verified & 22\\
TOTP code single use (G4) & verified & 98\\
Browser-secret secrecy (no exclusions) & verified & 3\\
Attempt bound to its browser (no exclusions) & verified & 18\\
Broker accepts only own transactions & verified & 3\\
\bottomrule
\end{tabular}
\end{table}

\textbf{Scope of the formal results.} The proofs hold for the modelled broker protocol under the encoded assumptions,
not automatically for the whole SSO. Encoded assumptions: TLS channels are secure; each Redis single-use operation is
atomic; the OIDC engine issues single-use authorization codes and checks the PKCE verifier; memberships do not change
during a run. Outside the model: the proof grant, handoff and recovery flows, which are covered by tests only; the TOTP
acceptance tolerance and clocks; the attempt limit and therefore online guessing; revocation timing; and the
correctness of the C\# implementation, which the tests and measurements of Section~\ref{sec:eval} address.

\section{Security Analysis}\label{sec:security}

Table~\ref{tab:findings} maps the nine identity-related penetration-test findings (V1--V9) to root causes, mechanisms
and goals; Section~\ref{sec:eval} reports each as a reproduced attack. G1, G5 and G7 are argued informally: interactive
tokens come only from the proof grant or the broker flow, both of which check password and TOTP server-side; product
access needs scope and audience together and broker tokens are typed; and discovery and login return one generic
failure for every account state. For online guessing, an attacker with $n$ guesses per window against $10^6$ possible
codes, each accepted across $w$ adjacent time steps, succeeds with probability about $n w / 10^6$ per window; with the
deployed attempt budget this is below $10^{-4}$.

\begin{table*}[t]
\centering
\caption{Penetration-test findings, root causes and mechanisms}\label{tab:findings}
\footnotesize
\begin{tabularx}{\textwidth}{@{}lp{3.2cm}XXl@{}}
\toprule
ID & Finding & Root cause & Mechanism & Goal\\
\midrule
V1 & MFA bypass via authentication chain & Password grant trusted client-supplied ``already verified'' markers & Proof
grant; password grant removed by a migration that cannot roll back & G1\\
V2 & TOTP brute force & Per-process counters reset across replicas and challenges & Shared Redis counters per user and
per challenge; atomic challenge consumption & G1, G4\\
V3 & Password brute force & Lockout only; no distributed identifier or IP limit & Lockout plus distributed identifier
and IP limits; discovery uses the same checks & G1\\
V4 & Account and client enumeration & Organization/client discovery answered for an e-mail alone & Discovery requires a
correct password; one generic failure for unknown, disabled or locked accounts & G7\\
V5 & Onboarding tenant isolation & Query trusted a caller-chosen organization & Bound to the authenticated organization;
cross-tenant access needs permission \emph{and} an internal organization & G3\\
V6 & Role tenant isolation & Legacy role endpoints not filtered by organization & Organization filter; role type taken
from the database & G3, G5\\
V7 & API documentation and resource enumeration & API documentation and resource listing exposed & Documentation only
in development; resource APIs need internal context and permission & G7\\
V8 & Authenticator secret reset & Setup endpoint reset a key for any e-mail & Setup needs the password-authenticated
enrollment challenge; the setup endpoint never resets an enrolled key (resets go through the recovery flow of
\S\ref{sec:recovery}) & G1\\
V9 & Client-details authorization & Already restricted before the test & Regression test that internal context and
permission are both required & G5\\
\bottomrule
\end{tabularx}
\end{table*}

\subsection{Residual Risks}\label{sec:residual}
\begin{enumerate}
\item \textbf{Live relay.} A stolen password plus a phished, live-relayed code defeats step-up
(Section~\ref{sec:formal}). Mitigation: an origin-bound factor (WebAuthn) for broker confirmation.
\item \textbf{Bearer tokens.} Access tokens are not bound to their sender; a token stolen between broker and API is
usable until it expires. Mitigation: DPoP~\cite{rfc9449} or mTLS~\cite{rfc8705}.
\item \textbf{Test-only relaxations.} Relaxed MFA checks for non-production environments must never reach production.
Mitigation: refuse such settings on production infrastructure at start-up, and use synthetic data in test environments.
\item \textbf{Local-only JWT validation.} An API that validates JWTs but never queries the SSO keeps honouring a revoked
user's token until expiry; G6 applies only to APIs that use the permission library.
\item \textbf{Broker consent.} Consent towards the end AI client is the broker's responsibility.
\end{enumerate}

\section{Evaluation}\label{sec:eval}

\textbf{Evidence categories.} We keep five kinds of evidence apart. \emph{Formal verification}
(Section~\ref{sec:formal}): properties proved within the model and its assumptions. \emph{Regression tests}:
implementation behaviour exercised by the developer-written suite with in-memory databases and fakes.
\emph{Integration tests}: the subset run against real PostgreSQL and Redis. \emph{Component-level measurements}: the
system's classes timed and raced in a local harness. \emph{Independent assessment}: the original penetration test, which
found the nine issues; no independent re-test of the fixes on the deployed system is part of this study.

\textbf{Target and environment.} We exported the system's committed source unchanged except for the target framework,
compiled it for .NET~10 and ran it on the .NET 10.0.9 runtime; every number in this section comes from that build. As a
cross-check, the original .NET~9 build also passed all 801 test cases. All experiments ran on one Apple M2 Pro laptop
(10 cores, 16\,GB, macOS 15.3) over the loopback interface, with disposable PostgreSQL 16.15 and Redis 8.10.2
instances. The measurement harness links the SSO's own classes and calls them in process; it does not exercise the
deployed HTTP application, the OIDC engine or a network between hosts. Table~\ref{tab:experiments} lists every
experiment.

\begin{table*}[t]
\centering
\caption{Experiments: code exercised, infrastructure, topology, samples and method}\label{tab:experiments}
\footnotesize
\begin{tabularx}{\textwidth}{@{}lXXXll@{}}
\toprule
Experiment & Code exercised & Infrastructure & Topology & Samples & Method\\
\midrule
Unit tests & Controllers, handlers, validators, stores & In-memory database; fakes & One process & 782 cases & pass/fail\\
Integration tests & As above, with real stores & PostgreSQL, Redis & One process; two store instances for atomicity
tests & 19 cases & pass/fail\\
Race, in-process & Proof, attempt and TOTP stores & Redis & One process, two connections, 32 tasks & 1,000 trials per
check & count of winners\\
Race, two processes & Same & Redis & Two OS processes $\times$ 16 tasks, released together by a coordinator & 1,000
trials per check & winners; time overlap\\
Latency & Stores and request policy & Redis & One process, sequential & 10,000 after 500 warm-up & p50/p95/p99\\
Revocation & Permission library & Redis cache; stub SSO & One process, 60 concurrent users & 60 users & time to first
denial\\
Formal & Tamarin model (\S\ref{sec:formal}) & --- & --- & 8 lemmas & automatic proof\\
\bottomrule
\end{tabularx}
\end{table*}

\subsection{Regression Suite}
The repository contains 456 xUnit test methods, expanding to 801 cases. With PostgreSQL and Redis attached, all 801
passed. Without them, 782 passed and the 19 integration cases (locks, migration SQL, cross-replica atomicity,
enrollment transactions) are skipped by design. The suite includes 25 tests of MFA enrollment and recovery: failures
before and after key rotation, MFA disablement and cache writes, competing resets and verifications, and transaction
rollback. The recovery-reset regressions were first confirmed to fail without the transaction fix.

\subsection{Attack-by-Attack Results}
Table~\ref{tab:attacks} reports, for each finding and for the broker and recovery flows, the attack the tests perform,
the expected and observed outcomes, and the test conditions. Every observed outcome matched the expected one.

\begin{table*}[t]
\centering
\caption{Reproduced attacks: attempted, expected and observed outcomes (all observed outcomes match)}\label{tab:attacks}
\footnotesize
\begin{tabularx}{\textwidth}{@{}lXXll@{}}
\toprule
ID & Attack attempted & Expected outcome & Observed & Conditions\\
\midrule
V1 & Token request with the raw password grant and forged ``TOTP verified''/``skip password'' markers & No token &
Rejected & In-process token endpoint\\
V1 & Replay a used proof; redeem after expiry or after a security-stamp change & Rejected & Rejected & In-memory DB\\
V2 & Wrong TOTP codes spread over two service instances and fresh challenges & Shared limit; no reset by a new challenge
& Limit held & Real Redis\\
V3 & Repeated wrong passwords; correct password on a locked account & Generic error, then lockout & As expected &
In-memory DB\\
V4 & Discover organizations/clients with an e-mail only, or for unknown, locked or disabled accounts & Same generic
failure for all & As expected & In-memory DB\\
V5 & Read another tenant's onboarding requests & Denied unless internal organization \emph{and} admin permission &
Denied & In-memory DB\\
V6 & List, read or update roles of another tenant & Nothing returned; update refused & As expected & In-memory DB\\
V7, V9 & Enumerate API resources or read client details without internal context or permission & Denied & Denied &
In-memory DB\\
V8 & Read or reset an authenticator with an e-mail alone; reuse an enrollment challenge & Denied & Denied & In-memory
DB\\
\midrule
G3 & Switch tenant with an organization header during handoff or the broker flow & Selected tenant kept; no fallback &
Kept & In-memory DB\\
G2 & Reuse a broker confirmation cookie for another transaction or client; widen scopes & Rejected & Rejected &
In-process\\
G2 & Use an ordinary SSO session, or another client's cookie, in place of broker confirmation & Login required; no code
& As expected & In-process endpoints\\
G2, G4 & Full browser $\to$ MFA $\to$ code $\to$ JWT $\to$ userinfo flow, then replay & First succeeds; replay rejected
& As expected & In-process endpoints\\
G6 & Revoke access between confirmation and token issuance or userinfo & Token and userinfo refused & Refused &
In-memory DB\\
G1 & Competing recovery reset and TOTP verification on one challenge & One wins; loser leaves recovery codes untouched
& As expected & In-memory DB\\
G1 & Fail a recovery reset after key rotation, MFA disablement or cache write & Original authenticator and recovery
code preserved & Preserved & Real PostgreSQL\\
\bottomrule
\end{tabularx}
\end{table*}

\subsection{Concurrency Across Processes}
Because the SSO runs as several replicas whose only shared single-use state is in Redis, we raced each single-use check
in two set-ups (Table~\ref{tab:race}). \emph{In-process}: 32 tasks in one process, split over two Redis connections.
\emph{Two processes}: two separate operating-system processes, each with its own connection pool and its own store
instances, received the same resource from a coordinator process and fired 16 attempts each at an agreed instant. We
recorded each process's attempt interval to confirm that the two processes genuinely overlapped. In every trial, in
both set-ups, exactly the expected number of attempts succeeded, and wins were split almost evenly between the
processes. This is evidence about the stores and Redis under contention between independent processes; it is not a
test of full SSO replicas behind a load balancer, which would add HTTP handling but no further shared single-use state.

\begin{table}[t]
\centering
\caption{Race tests: trials (of 1,000 per check) with the expected number of winners. Overlap: trials in which the
two processes' attempts overlapped in time}\label{tab:race}
\footnotesize
\begin{tabular}{@{}lcccc@{}}
\toprule
 & & In-process & \multicolumn{2}{c}{Two processes}\\
Single-use check & Exp. & As exp. & As exp. & Overlap\\
\midrule
Proof redemption & 1 & 1000 & 1000 & 953\\
Broker attempt & 1 & 1000 & 1000 & 984\\
Same TOTP code & 1 & 1000 & 1000 & 982\\
TOTP limit (burst) & 5 & 1000 & 1000 & 986\\
\bottomrule
\end{tabular}
\end{table}

\subsection{Component-Level Latency}
Table~\ref{tab:latency} reports 10,000 sequential operations against local Redis after 500 warm-up iterations. The
broker's complete server-side check path costs 0.82\,ms at the median and 1.73\,ms at the 99th percentile; the
in-process request-policy check costs about 10\,$\mu$s. These figures isolate the mechanisms' own cost. They are
\emph{not} the end-to-end cost of a broker authorization, which also includes HTTP handling, the OIDC engine, a browser
round trip and network latency to a remote Redis; we did not measure it.

\begin{table}[t]
\centering
\caption{Latency of security operations ($\mu$s; $n$ = 10,000)}\label{tab:latency}
\footnotesize
\begin{tabular}{@{}lrrr@{}}
\toprule
Operation & p50 & p95 & p99\\
\midrule
Request-policy check (in-process) & 10 & 21 & 28\\
Proof issue & 160 & 235 & 365\\
Proof consume & 167 & 248 & 382\\
Broker attempt create & 159 & 234 & 360\\
Broker attempt read & 163 & 235 & 371\\
TOTP attempt limit & 162 & 239 & 375\\
TOTP code consume & 162 & 234 & 349\\
Broker attempt consume & 164 & 239 & 348\\
\textbf{Broker server path (total)} & \textbf{821} & \textbf{1135} & \textbf{1735}\\
\bottomrule
\end{tabular}
\end{table}

\subsection{Revocation Delay}
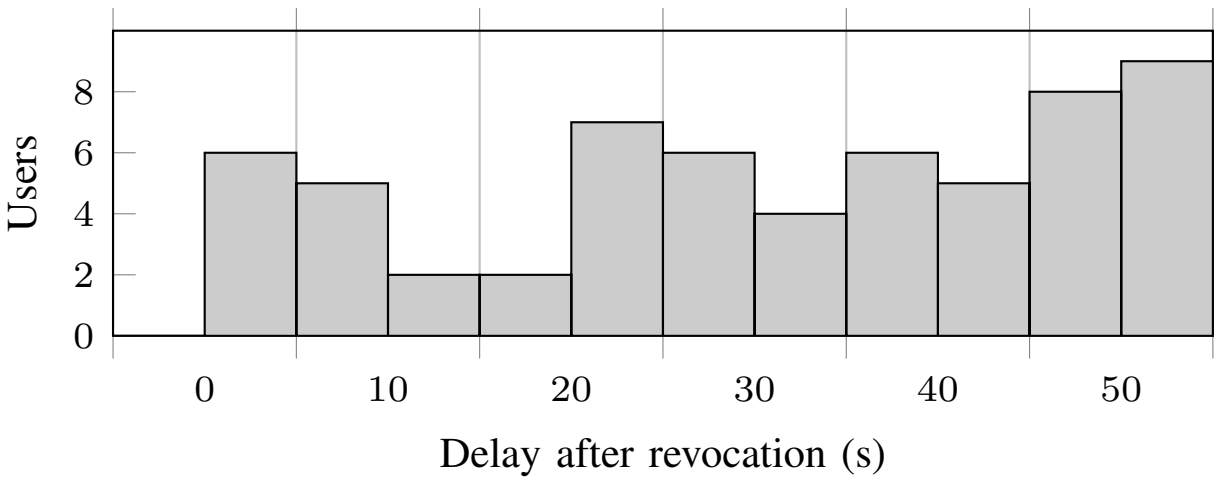
\begin{figure}[t]
\centering
\begin{tikzpicture}
\begin{axis}[width=\columnwidth,height=3.6cm,ybar interval,xmin=0,xmax=60,ymin=0,ymax=10,
xtick={0,10,20,30,40,50,60},ytick={0,2,4,6,8},xlabel={\footnotesize Delay after revocation (s)},
ylabel={\footnotesize Users},tick label style={font=\scriptsize}]
\addplot[fill=gray!40,draw=black] coordinates {(0,0) (5,6) (10,5) (15,2) (20,2) (25,7) (30,6) (35,4) (40,6) (45,5) (50,8) (55,9) (60,0)};
\end{axis}
\end{tikzpicture}
\caption{Measured revocation delay for 60 users (5\,s bins). The one-minute bound holds; the spread follows from where
revocation falls within each cache entry's lifetime.}\label{fig:revocation}
\end{figure}

We measured G6 with the production permission library, a Redis cache and a stub SSO endpoint. Sixty users each filled
the cache, waited a random 0--60\,s, were revoked at the SSO, and then polled every 100\,ms until the permission
disappeared. Fig.~\ref{fig:revocation} shows the distribution: median 35.8\,s, 95th percentile 57.8\,s and a maximum
observed delay of 59.3\,s. The one-minute bound itself follows from the library's cache lifetime; the experiment shows
that the implementation does not exceed it, not that the bound holds in every deployment. Machine tokens are
introspected on every request and have no such window.

\section{Maintenance and Long-Term Posture}\label{sec:maint}

The upstream IdentityServer4 repository is archived~\cite{ids4}, and the deployment uses a community-maintained
fork~\cite{cnblogs} whose last code change at the time of writing dates from May 2025. This is a real risk for a
financial deployment, and we state its limits plainly. (i) Security fixes depend on a community maintainer without a
published support policy; the operator must track the fork and the underlying ASP.NET Core releases and be ready to
patch locally. (ii) The design limits exposure to the engine: every mechanism in this paper lives in roughly 1,600
lines of the deployment's own code behind standard extension points (Table~\ref{tab:ext}), and none modifies the engine.
(iii) The same extension points exist in the commercially supported successor, Duende IdentityServer, which makes
migration largely mechanical; an OpenIddict migration would map them to event handlers. The regression suite and the
attack tests of Table~\ref{tab:attacks} are the acceptance criteria for any such migration.

\section{Discussion and Lessons Learned}

\begin{itemize}
\item \textbf{Never let a client describe its own authentication.} Every critical finding came from trusting a
client-supplied claim of earlier verification; a short-lived, server-held proof removes the class.
\item \textbf{Single use belongs in the shared store.} Process-local counters failed once the service scaled out; three
Redis primitives covered every case and held under contention.
\item \textbf{Pin the client's whole configuration, not just its ID,} so that a configuration change fails closed.
\item \textbf{The tenant is a security parameter;} it must come from an authenticated session and be signed into the
token.
\item \textbf{Re-check at every point of use,} and state the revocation bound explicitly.
\item \textbf{Make rollbacks and recovery safe.} A migration that can restore a vulnerable grant is a latent
vulnerability, and an authenticator reset that fails half-way must leave the account as it was.
\item \textbf{Keep agent flows separate from other clients.} The broker's confirmation must not be satisfiable by an
ordinary login session, and the broker must not change how other clients log in.
\item \textbf{Formal models find the factor's limit, not just bugs.} The only attack Tamarin found is inherent to TOTP,
and the model separated it from approval transfer, which it ruled out; tests of the intended paths showed neither.
\end{itemize}

\textbf{Limitations.} This is a single-system study. The formal model abstracts TLS, Redis and the TOTP window, and
covers the broker flow only; the proof grant, handoff and recovery flows are covered by tests. Latency was measured at
component level against local Redis. The test suite was written by the system's developers; an independent re-test of
the deployed system was outside our scope.

\section{Conclusion}

For the flows and APIs that use its mechanisms, a multi-tenant financial SSO can keep every token bound to one tenant
and one product set and, for AI agents, to one fresh human approval, using only standard OIDC extension points. Within
its stated assumptions, a Tamarin model confirms that the human approval agrees with the agent's transaction and cannot
be moved between browsers; it also shows that TOTP remains open to live phishing relay, which only an origin-bound
factor would close. The penetration-test findings are blocked in the code base's tests, and component-level
measurements show sub-millisecond overhead and revocation within the one-minute cache bound. APIs that skip the
permission library, bearer-token theft, test-only relaxations and the unmaintained upstream engine remain open risks.

\section*{Artifact Availability}
An artifact accompanies this paper, and its reproducibility differs by part. \emph{Re-runnable by
anyone:} the Tamarin model, which reproduces Table~\ref{tab:lemmas} in under 2\,s, with the full prover output and the
attack trace. \emph{Recomputable by anyone:} every number in Section~\ref{sec:eval}, from the raw per-sample and
per-trial data with an included standard-library script. \emph{Not re-runnable externally:} the test suite and the
measurement harness, which link against the platform's proprietary source; their per-test outcomes are included with
identifying names removed. Product names, hostnames, client identifiers and internal configuration values are omitted
throughout, and all findings were remediated before writing.

\end{document}